\documentclass[10pt,letterpaper,twocolumn]{article}
\usepackage{graphicx} 
\usepackage{siunitx}
\usepackage{amsmath}
\usepackage[T1]{fontenc}
\usepackage{lmodern}
\usepackage[margin=0.75in]{geometry}
\usepackage{stfloats}
\usepackage{microtype}
\usepackage[numbers,sort&compress]{natbib}

\usepackage[font=small,labelfont=bf]{caption}
\usepackage{placeins}
\usepackage{needspace}
\makeatletter
\renewcommand{\tagform@}[1]{\maketag@@@{\textbf{(\ignorespaces#1\unskip\@@italiccorr)}}}
\makeatother
\usepackage{xurl}
\usepackage[hidelinks]{hyperref}
\date{}

\title {Continuous Manufacturing, Dynamic Control, and Array Synchronization of Long Supercoiled Artificial Muscle}

\newcommand{\CMaffiliations}{L. Cheng, S. Xue, J. Yu, S. Tawfick\\Department of Mechanical Science and Engineering, The Grainger College of Engineering,\\University of Illinois Urbana-Champaign, Urbana, IL 61801, USA\\[2pt]Q. Wang\\Querrey Simpson Institute for Bioelectronics, Northwestern University, Evanston, IL 60208, USA}

\newcommand{\CMcorrespondence}{Corresponding author: Sameh Tawfick; email: tawfick@illinois.edu}

\author{Liuyang Cheng, Qiong Wang, Shenbo Xue, James Yu, Sameh Tawfick\textsuperscript{*}\\[3pt]\small\CMaffiliations\\\small\CMcorrespondence}

\begin{document}

\twocolumn[
\begin{@twocolumnfalse}
\maketitle\noindent{\small\textbf{Keywords:} artificial muscles, continuous manufacturing, twisted and coiled polymer actuators, electrothermal actuation, trial-to-trial learning}\par\smallskip

\begin{abstract}
    Supercoiled artificial muscles are a type of twisted and coiled polymer actuators (TCPA) which offer advantages over their monocoiled counterparts in antagonistic and cyclic robotic uses. These advantages stem from their nonlinear force--displacement response during passive stretching and their large active-to-passive force ratios. However, they are more difficult to produce than monocoiled muscles due to the hierarchical assembly steps. Here, we present a continuous muscle manufacturing machine (CM3) to automatically and precisely ply three nylon fibers with an integrated central heating wire, perform mandrel coiling for spring index control, and continuously collect supercoiled muscles on a spool. We study the nontrivial kinematics of plying 3 nylon fibers around the heating wire. CM3 enables comparative studies of the effect of twist density and spring index on the passive compliance and total (actuated) force--strain responses of continuously and discretely manufactured muscles. Within the tested conditions, increasing nominal twist density increases specific work capacity to 19.7 \si{\joule\per\kilogram}, a value approximately equal to natural muscles, and free-end stroke to \SI{16}{\percent}. For longer runs, CM3 is estimated to increase preparation and fabrication throughput and reduce active labor per meter by 99.2 \%. To demonstrate dynamic control, we built a 32-unit LED array using two approximately 0.5~m long CM3 muscles per unit. Adaptive trial-to-trial learning coordinates a traveling wave in the TCPA array, with mean-height and amplitude root-mean-square errors below 1~mm after 10 trials.
\end{abstract}
\end{@twocolumnfalse}
\vspace{1em}
]

\section{Introduction}

Twisted and coiled polymer actuators (TCPA), which are considered to be among the most practical artificial muscles, are known for their cost-effective manufacturability, large stroke, and high specific power densities~\cite{Mirvakili2018ArtificialChallenges, Leng2021RecentMuscles, Schenk2026ReviewPerspective}. The basic fabrication strategy for TCPAs is to insert a large number of twists into polymer fibers so that, under certain uniaxial tension, partial twist converts into fiber coiling~\cite{Love1920AElasticity}. Haines et al.~\cite{Haines2014ArtificialThread} established this approach for polymer fishing lines and demonstrated thermally driven axial contraction in the coiled geometry. Following this path, researchers investigated torsional performance~\cite{Aziz2016ControlledFiber}, heterogeneous fiber combinations~\cite{Kim2018DoubleNylon,Yin2018FabricationAlloy}, multi-yarn structures~\cite{Kongahage2021TwistedMuscles}, and supercoiled architectures~\cite{Tsai2026HierarchicalRobotics}. TCPA research has evolved from twisted mono-fiber to more complex composite structures. Researchers also made substantial progress in TCPA mechanics and physics~\cite{Wang2024TheActuators}, biomimetic performance characterization~\cite{Witham2025CoilMuscles}, manufacturing-parameter optimization~\cite{Zhang2025Data-efficientLearning}, and adaptive control~\cite{Hammond2022RobustMuscles}. Model-based feedforward and feedback control have been demonstrated for supercoiled polymer artificial muscles~\cite{Yip2017OnMuscles}. Data-driven models have also been used to predict the dynamic response of twisted and coiled actuators under forced-air cooling~\cite{Daemi2026Data-BasedActuators}. These studies have enhanced human understanding, expanded the capabilities of fiber-based artificial muscles, and supported their use in increasingly complex systems.

\begin{figure*}[t!]
\centering
\includegraphics[width=\textwidth,height=0.76\textheight,keepaspectratio]{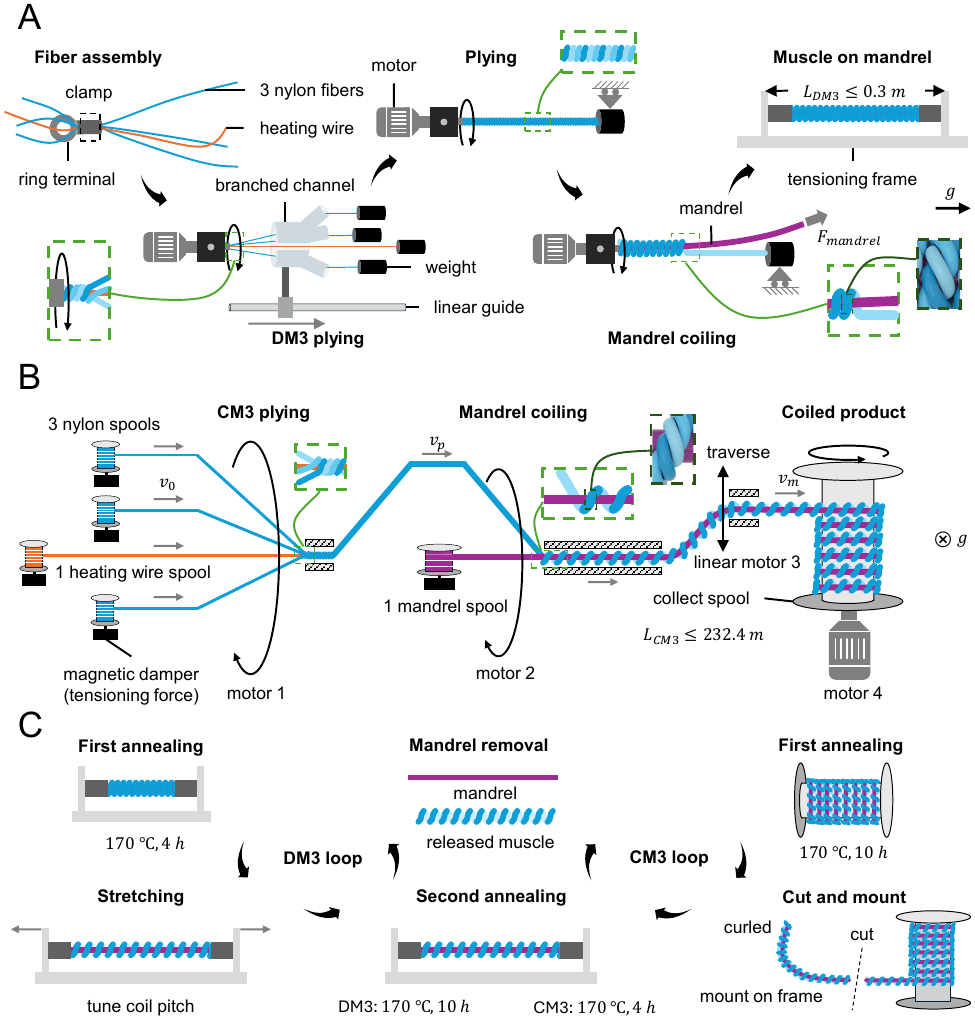}
\caption{Discrete and continuous manufacturing of supercoiled twisted and coiled polymer actuators (SC-TCPA). (A) Discrete muscle manufacturing machine (DM3), including fiber assembly, plying, mandrel coiling, and mounting on a tensioning frame. (B) Continuous muscle manufacturing machine (CM3), integrating plying, mandrel coiling, and collection. Motors 1, 2, and 4 drive plying, coiling, and collection, respectively. Motor 3 provides transverse motion to avoid winding accumulation at a single spot. The maximum one-trial fabrication capacity of CM3 is estimated from the collector spool diameter. (C) Post-processing workflows, including annealing, stretching or cutting, mounting, and mandrel removal.}
\label{fig:manufacturing}
\end{figure*}

\begin{figure*}[t!]
\centering
\includegraphics[width=\textwidth,height=0.76\textheight,keepaspectratio]{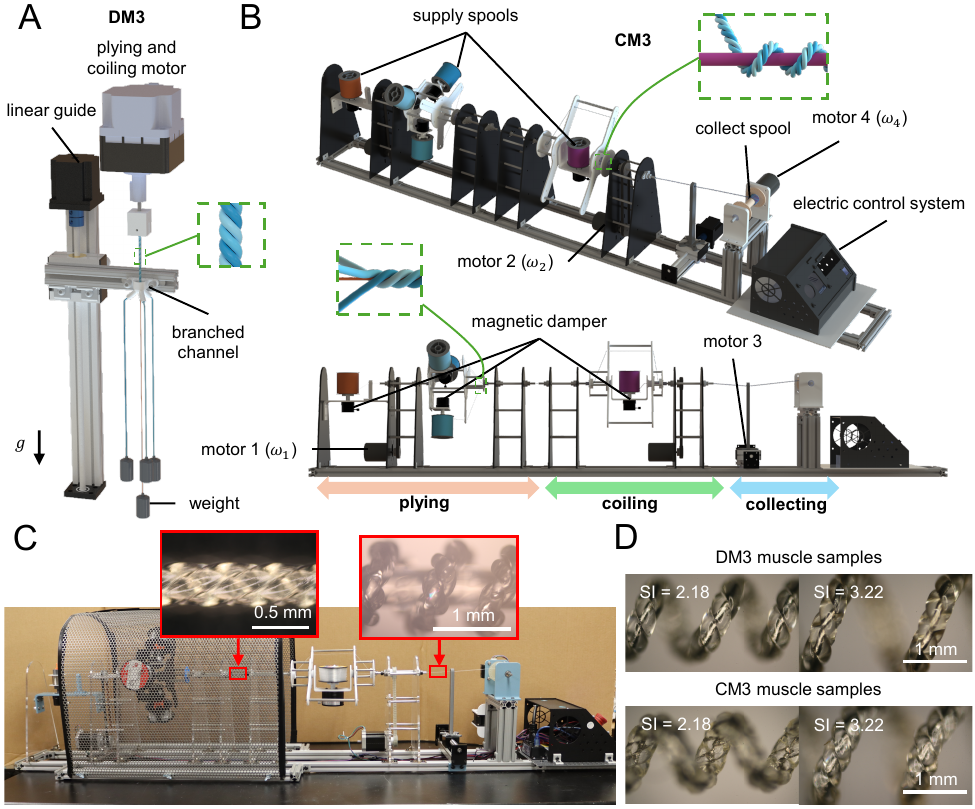}
\caption{SC-TCPA manufacturing machines and the resulting muscle geometries. (A) DM3 machine with a linear guide and a plying/coiling motor. (B) CM3 device, showing the supply spools, magnetic dampers, plying and coiling stages, collection mechanism, and electrical control system. (C) Photograph of the CM3 machine with magnified views of the plied and coiled structures; scale bars are 0.5 and 1~mm, respectively. (D) Optical images of DM3 and CM3 muscles at spring indices of 2.18 and 3.22; scale bars are 1~mm.}
\label{fig:apparatus}
\end{figure*}

Meanwhile, growing TCPA demands have pushed researchers to pursue automated, continuous manufacturing. Since many common points are shared between artificial muscle and textile manufacturing~\cite{Abhari2018UsingYarns, Assi20213DComposites}, researchers have explored ways to apply textile crafts to artificial muscle fibers~\cite{Maziz2017KnittingMuscles, Huniade2024TextilePolymers, Uluturk2025ScalableYarn, Silva2023ActiveFilaments, Wang2024KnittableTextiles}. Beyond textile assemblies, applications that require long, individually controlled muscle fibers also motivate continuous TCPA manufacturing. Toward this goal, Mersch et al.~\cite{Mersch2023ContinuousMuscles} and Li et al.~\cite{Li2024EffectiveApplications} independently developed continuous automated TCPA manufacturing methods incorporating electric heating.  These studies provide foundations and different routes for manufacturing long TCPAs. However, applying long artificial muscles at large scale requires a practical way to select fabrication parameters as well as adaptive control to coordinate muscle motions in an array. 

Here, we introduce a continuous manufacturing machine (CM3) for supercoiled (SC-) TCPA with a central heating wire. Tsai et al.~\cite{Tsai2026HierarchicalRobotics} previously showed that this architecture improves the performance, particularly in antagonistic arrangements, due to the unusual force-displacement J-curve of SC architectures. For monocoiled muscles arranged antagonistically, like the biceps and triceps, the work of the contracting muscle is partially used to stretch the other muscle. However, the unusual biointelligent design of natural muscles with their J-curve response and high active-to-passive force ratios preserves most of the contracting muscle work to be used in useful work output. This becomes particularly important in work cycles such as locomotion, and Tsai et al. \cite{Tsai2026HierarchicalRobotics} demonstrated several designs for vertical rope climbing robots. Moreover, the SC-TCPA exhibits higher thermal uniformity during electrothermal actuation. Using a quasi-static characterization approach, we show that continuously and discretely manufactured muscles show broadly comparable performance across the measured metrics. We establish a geometric-kinematic model to guide manufacturing parameters for fabricated muscle actuation performance. We estimate scalability using fabrication production rate and required average labor input to provide a baseline for industrial production.  Finally, to illustrate the application potential of long TCPAs, we developed an adaptive control algorithm with trial-to-trial learning to coordinate muscle motion in an array and form a stable traveling wave. Collectively, these results establish a foundation for scaling artificial muscles from individual actuators to complex, coordinated systems, broadening their potential in robotic applications. 

\section{Results}

\begin{figure*}[t!]
\centering
\includegraphics[width=\textwidth,height=0.76\textheight,keepaspectratio]{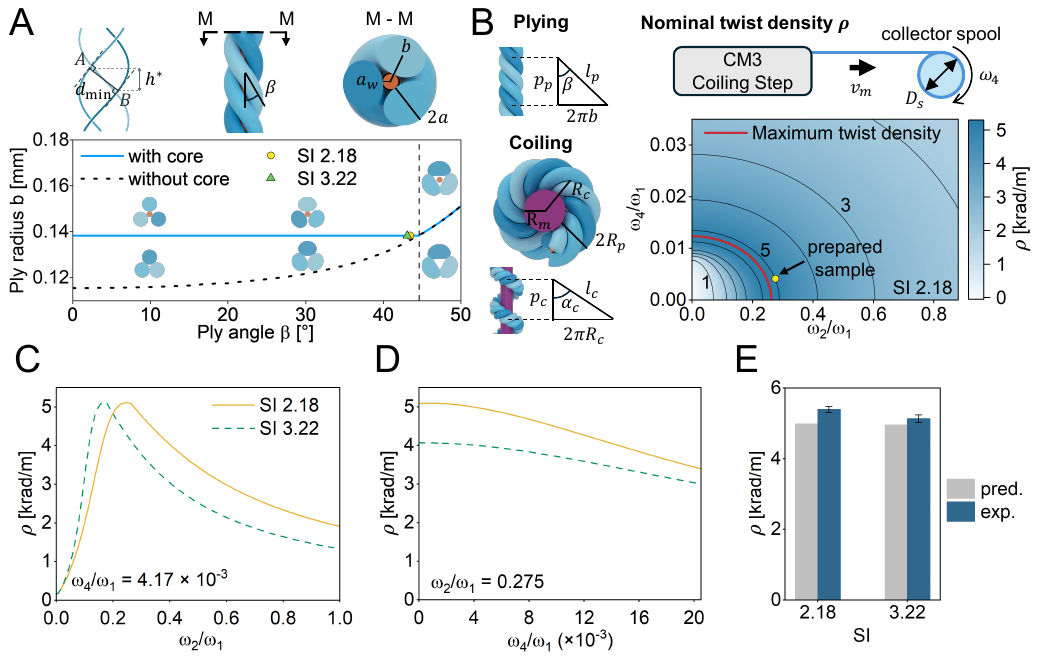}
\caption{Geometric twist-density model. (A) The minimum distance $d_{min}$ between the center lines of three plied fibers, M--M cross-sections showing the projected fiber shape for ply angle $\beta$, and the calculated ply radius $b$ as a function of ply angle $\beta$ with and without a heating-wire core. The vertical dashed line marks the onset of fiber--wire separation at a ply angle of approximately $45^{\circ}$. The calculated fiber cross-sections as a function of $\beta$ are depicted along the curves. The circle and triangle symbols mark the prepared samples. (B) Plying, coiling, and collection geometry and the predicted nominal twist density $\rho$ versus motor-speed ratios $\omega_2/\omega_1$ and $\omega_4/\omega_1$ for SI 2.18. The red line indicates maximum predicted twist density, and the yellow marker indicates the prepared sample. (C) Predicted $\rho$ for SI 2.18 and 3.22 as $\omega_2/\omega_1$ varies at fixed $\omega_4/\omega_1=4.17\times10^{-3}$. (D) Predicted $\rho$ for SI 2.18 and 3.22 as $\omega_4/\omega_1$ varies at fixed $\omega_2/\omega_1=0.275$. Solid and dashed curves denote SI 2.18 and 3.22, respectively. (E) Predicted and measured twist densities at SI 2.18 and 3.22. Error bars show the standard error of the mean from three timing measurements per spring index.}
\label{fig:model}
\end{figure*}

\subsection{Continuous Muscle Manufacturing}

The supercoiled artificial muscle manufacturing method is called the continuous muscle manufacturing machine (CM3) and is based on an existing TCPA fabrication method previously reported by Tsai et al.~\cite{Tsai2026HierarchicalRobotics}. Because the previous fabrication method is a discrete muscle manufacturing method, we call it DM3. The DM3 fabrication procedure involves five distinct steps, as shown in Figure~\ref{fig:manufacturing}A. The core concept is to ply and coil three nylon fibers together, with a Nichrome wire embedded in the center of the three polymer fibers. Embedding a Nichrome wire in the center provides an integrated resistive heater for electrothermal actuation. However, due to the dimensional constraints of fabrication setups such as linear guides (Figure~\ref{fig:apparatus}A and \textit{SI Appendix}, Figure~S4), the fabricated muscle length usually remains short. With traditional muscle manufacturing equipment, the maximum length of the as-fabricated supercoiled muscle is around 300~mm. In addition, the complex procedure requires high skills and extended work duration. 

The CM3 establishes a continuous, automated fabrication process by integrating plying, mandrel coiling, and collection without requiring a proportionally longer processing apparatus (Figure~\ref{fig:apparatus}B). In Figure~\ref{fig:manufacturing}B, the CM3 fabrication process also includes a plying step similar to that of the DM3. However, CM3 receives continuous raw-material supplies from 3 spools of nylon fiber and a spool of Nichrome wire rather than discrete fiber segments. Magnetic dampers connected to the spools provide approximately constant tensioning forces for the nylon fibers and Nichrome wire. For the mandrel coiling step, the mandrel is also supplied continuously from a spool with a larger nylon fiber diameter. The plied yarns from the plying step are forced to coil on the mandrel fiber at the designed angle and coil pitch, as shown in Figure~\ref{fig:apparatus}C. These coiled products continue along the pipeline and are collected by the collector spool. To prevent the winding from accumulating at the same point on the collector spool, a linear motor performs a periodic traverse motion. Once set up correctly, the process does not require human involvement until the fabrication ends. Moreover, the muscle length as-made is much greater than that of DM3. The estimated collection capacity of the current setup is 232~m. More detailed explanations are included in the \textit{SI Appendix}.

DM3 and CM3 require different annealing procedures  (Figure~\ref{fig:manufacturing}C). DM3 requires a first annealing to temporarily set the shape and a second annealing to set it permanently after tuning the coil pitch. The stretching during annealing eliminates the coil-coil contact state, which limits contraction at low load. In theory, CM3 requires only one permanent shape-setting step. In practice, however, it is very difficult to separate the coiled muscle from the mandrel when it is curved on the collection spool. Hence, we usually cut the needed muscle length from the first-annealed collector spool, straighten it on a frame, and anneal it again briefly. In Figure~\ref{fig:apparatus}D, we show the optical images of manufactured SC-TCPA from both methods. By changing the mandrel diameter, we manufactured muscles with two spring indices (SI). As the microscope images show, SC-TCPA from different methods have very similar geometry at the same SI. This shows that CM3 can replicate the hierarchical coiled geometry of the supercoiled muscles as DM3 does. 

\subsection{Modeling and Validation of Nominal Twist Density}

For SC-TCPA, twist is a critical manufacturing parameter that governs the actuation performance. Many previous studies have investigated this relationship and shown that twist density affects the performance of TCPAs, in both torsion \cite{Aziz2016ControlledFiber} and contraction \cite{Wang2024TheActuators, Mersch2023ContinuousMuscles}. However, in CM3, the number of turns is not directly controlled like in DM3, instead it is set by controlling other process parameters.  We therefore developed a geometric-kinematic model that predicts the nominal twist density from CM3 fabrication parameters to guide continuous manufacturing. 

Nominal twist density is the angular rotation inserted per unit precursor polymer fiber length, expressed in \si{\radian\per\metre}:

\begin{align} 
{\rho = \Theta / L_0 = \omega_1 / v_0}
\label{equation: NominalTwistDensity}
\end{align}

where $\Theta$ is the inserted rotation angle in radians and $L_0$ is the consumed precursor length of a single polymer fiber. Since, for CM3, all inserted twists come from motor 1, we can use the motor rotational speed $\omega_1$ directly. The precursor-fiber consumption speed $v_0$ is not controlled by a motor nor can be easily measured. Notably, $v_0$ differs from the axial collection speed of the coil on the mandrel because the fiber follows the hierarchical supercoiled (plied and coiled) contour. We therefore use a geometric model to estimate $v_0$ from the three motor speeds.

For a plied structure, the contour length of a single nylon fiber, $l_{\mathrm{p}}$, forms the hypotenuse of a right triangle with ply angle $\beta$. The adjacent and opposite sides are $p_{\mathrm{p}}$ and $2\pi b$ for one turn, where $b$ is the ply radius that measures the distance from the ply axis to the fiber center. Following the geometrical contact theory of Bohr and Olsen \cite{Bohr2011TheRope}, we determine the ply radius from the minimum separation between neighboring helical fiber centerlines. We model the centerlines of all three nylon fibers as helices with a phase shift of $\delta = 2\pi /3$. The $z$-axis is aligned with the ply axis. The distance $d$ between two points on neighboring nylon centerlines is defined as follows:

\begin{align} 
d^2(h) = 2b^2[1-\cos(\frac{h}{b} \tan\beta + \delta)] + h^2.
\label{equation: CenterlineDistance}
\end{align}

Here, $h$ is the axial offset between a pair of points on two neighboring centerlines. In Figure~\ref{fig:model}A, points A and B are the closest points on two neighboring fiber centerlines. The line segment AB is perpendicular to the tangent to each centerline at its respective point. Their axial offset is $h^*$, and the length of AB is the minimum distance $d_{\min}$. Mathematically, the equation is given as:

\begin{align}
\left.\frac{\mathrm{d}}{\mathrm{d}h} d^2(h)\right|_{h=h^*}
&= 2h^* + 2b\tan\beta\,
   \sin\!\left(\frac{2\pi}{3} + \frac{h^*}{b}\tan\beta\right)
   = 0.
\label{eq:minimum_centerline_distance}
\end{align}

We solve Equation~\ref{eq:minimum_centerline_distance} for the axial offset $h^*$ that minimizes the centerline separation, giving $d_{\min}=d(h^*)$.

Since we idealize nylon fibers as rigid circular rods with radius $a$, the minimum contact distance between two centerlines $d_{\min}$ equals $2a$. Therefore, the ply radius at contact is given as:

\begin{align} 
b_{\mathrm{contact}}(\beta)=\frac{2a}{\sqrt{2[1-\cos(\frac{h^*}{b}\tan\beta+\delta)]+(\frac{h^*}{b})^2}},
\label{equation: ContactRadius}
\end{align}

where $h^*$ is the variable that minimizes the distance function $d^2(h)$.

A heating wire of radius $a_{\mathrm{w}}$ sets a lower bound on $b$: the centerline of each nylon fiber must stay at least $a+a_{\mathrm{w}}$ from the wire axis. The ply radius is therefore

\begin{align} 
b(\beta)=\max[b_{\mathrm{contact}}(\beta),a+a_{\mathrm{w}}].
\label{equation: RadiusConstraint}
\end{align}

Figure~\ref{fig:model}A shows how the contact geometry changes with ply angle~$\beta$. At small~$\beta$, the nylon fibers touch the heating wire without contacting one another ($b_{\mathrm{contact}}(\beta)<a+a_{\mathrm{w}}$), so the core sets the ply radius~$b$. At larger~$\beta$, neighboring nylon fibers come into contact and determine~$b$, leaving a gap between the fibers and the heating wire. The M--M cross-sections illustrate this change across the vertical dashed line, which marks the contact switch. Loss of core contact removes the geometric support of the heating wire and can reduce ply stability during fabrication. Optical micrographs show examples of nonuniform coil spacing (\textit{SI Appendix}, Figure~S5). In Figure~\ref{fig:model}A, each marker corresponds to the highest nominal twist density we measured during stable fabrication at that spring index. Both points are located just to the left of the dashed line.

\begin{figure*}[t!]
\centering
\includegraphics[width=\textwidth,height=0.76\textheight,keepaspectratio]{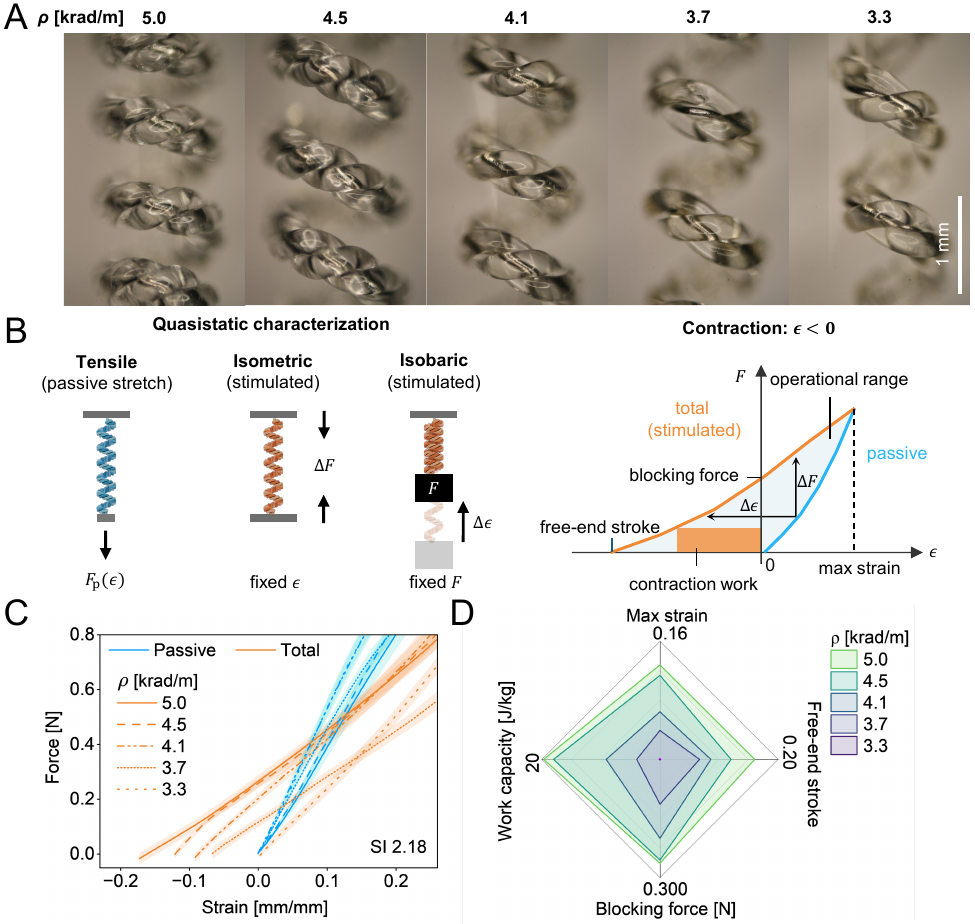}
\caption{Quasi-static characterization and effect of nominal twist density on CM3 muscles. (A) Optical images at nominal twist densities of 5.0, 4.5, 4.1, 3.7, and 3.3 \si{\kilo\radian\per\metre}, from left to right. Scale bar: 1~mm. (B) Passive tensile, stimulated isometric (fixed strain), and stimulated isobaric (fixed force) test schematics, and the operational range and performance metrics obtained from the passive and total force--strain curves. (C) Mean passive (blue) and total (orange) force--strain responses at SI 2.18. Line styles distinguish twist densities, and shaded bands show the standard error of the mean ($n=5$ samples per twist density). (D) Radar plot comparing maximum strain, free-end stroke, blocking force, and specific work capacity.}
\label{fig:quasistatic}
\end{figure*}

At the coiling stage (Figure~\ref{fig:model}B), the plied yarn follows a helix with coil angle $\alpha_{\mathrm{c}}$ and advances axially by one pitch $p_{\mathrm{c}}$ per coiling revolution. The axial collection speed is $v_{\mathrm{m}}=\omega_4D_{\mathrm{s}}/2$, where $D_{\mathrm{s}}$ is the effective winding diameter. In the sequential, inextensible model, the plied-yarn speed is $v_{\mathrm{p}}=\sqrt{v_{\mathrm{m}}^2+(R_{\mathrm{c}}\omega_2)^2}$ and $\tan\beta=b\omega_1/v_{\mathrm{p}}$. Here $R_{\mathrm{c}}$ is the radius of the coiled ply centerline; the circular-envelope approximation gives $R_{\mathrm{c}}=R_{\mathrm{m}}+b+a$, where $R_{\mathrm{m}}$ is the mandrel radius. We define the spring index as $\mathrm{SI}=R_{\mathrm{c}}/R_{\mathrm{p}}$, where $R_{\mathrm{p}}=a+b$ is the outer ply radius. Combining $v_0=v_{\mathrm{p}}/\cos\beta$ with these relations gives the precursor-fiber consumption speed:

\begin{align} 
{v_0 = \sqrt{(\frac{\omega_4D_{\mathrm{s}}}{2})^2 + (R_{\mathrm{c}} \omega_2)^2 + (b \omega_1)^2}}.
\label{equation: ConsumptionSpeed}
\end{align}

Substituting Equation~\eqref{equation: ConsumptionSpeed} into Equation~\eqref{equation: NominalTwistDensity} and dividing the numerator and denominator by the positive plying speed $\omega_1$ gives

\begin{align} 
\rho = \frac{1}{\sqrt{b^2+R_{\mathrm{c}}^2\left(\frac{\omega_2}{\omega_1}\right)^2+\frac{D_{\mathrm{s}}^2}{4}\left(\frac{\omega_4}{\omega_1}\right)^2}}.
\label{equation: FinalTwistDensity}
\end{align}

\begin{figure*}[t!]
\centering
\includegraphics[width=\textwidth,height=0.76\textheight,keepaspectratio]{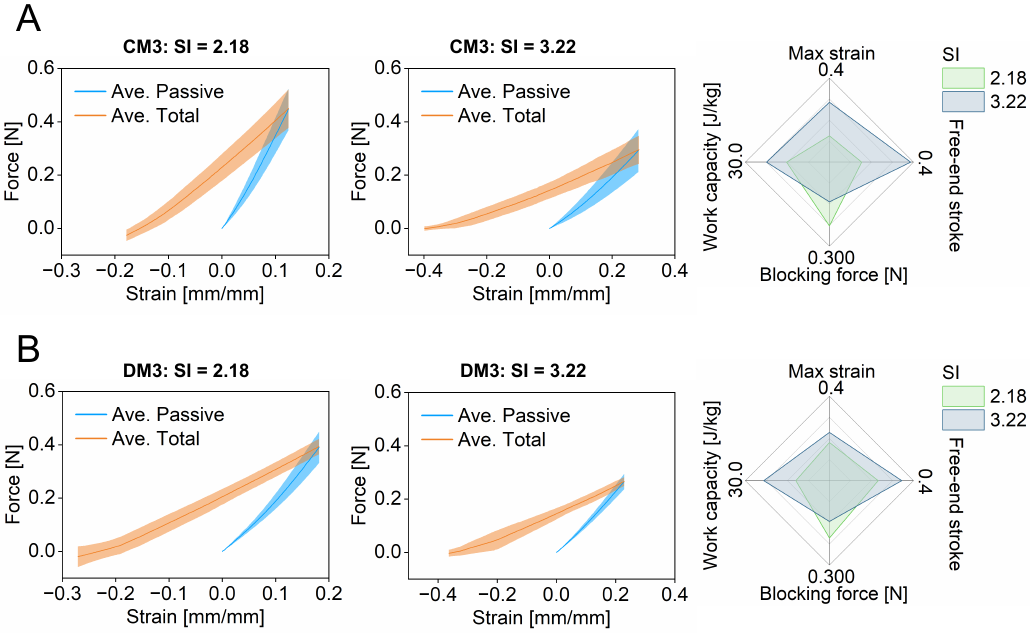}
\caption{Comparison of CM3 and DM3 muscle performance. (A) CM3 and (B) DM3 mean force--strain responses and corresponding radar plots at SI 2.18 and 3.22. Blue and orange curves show passive and total responses, respectively; the force--strain curves are means of five samples per group, with shaded bands showing one standard deviation. Radar plots compare maximum strain, free-end stroke, blocking force, and specific work capacity.}
\label{fig:route-comparison}
\end{figure*}

Here, $\omega_1$, $\omega_2$, and $\omega_4$ are the angular speeds of the plying, coiling, and collection motors, respectively. The coiling ratio $\omega_2/\omega_1$ and collection ratio $\omega_4/\omega_1$ can be set independently, but together they determine the ply angle for a given setup. Increasing all three motor speeds by the same factor raises the production rate without changing the nominal twist density.

The red line in Figure~\ref{fig:model}B traces the speed-ratio pairs that maximize the nominal twist density. In this model, $\rho$ equals the ply twist density, $\rho_{\mathrm{p}}=\sin\beta/b(\beta)$. The maximum occurs beyond the contact switch (dashed line in Figure~\ref{fig:model}A), at the ply angle $\beta_{\max}$ where the derivative of $\rho_{\mathrm{p}}$ with respect to $\beta$ is zero:

\begin{equation}
\left.\frac{\mathrm{d}}{\mathrm{d}\beta}\left[\frac{\sin\beta}{b(\beta)}\right]\right|_{\beta=\beta_{\max}}=0.
\label{equation: branch-limit}
\end{equation}

At fixed $\omega_4/\omega_1$, both spring indices reach the same predicted peak twist density, but the peak occurs at a lower $\omega_2/\omega_1$ for SI 3.22 than for SI 2.18 (Figure~\ref{fig:model}C). At fixed $\omega_2/\omega_1$, increasing $\omega_4/\omega_1$ lowers the predicted density for both spring indices over the range shown (Figure~\ref{fig:model}D). 

To test the model, we timed the consumption of a marked length of precursor fiber and calculated its nominal twist density from the rotation of motor~1 over that interval. At the two settings tested, the predicted twist densities differed from the measured means by \SI{7.6}{\percent} for SI 2.18 and \SI{3.5}{\percent} for SI 3.22 (Figure~\ref{fig:model}E). Potential sources of error include deformation of the nylon and mandrel fibers, as well as kinetic effects. 

\subsection{Quasi-static Characterization and Performance}

To assess the effect of twist density on performance, we fabricated CM3 muscles at SI 2.18 with nominal twist densities from 3.3 to 5.0 \si{\kilo\radian\per\metre} (Figure~\ref{fig:quasistatic}A). The TCPA characterization approach is based on the quasi-static method of Wang et al. \cite{Wang2026CharacterizationRegime}, which reconciles isobaric and isometric tests. Figure~\ref{fig:quasistatic}B shows how the passive (unactuated) and total (actuated) force--strain curves define the operating range. The force difference $\Delta F$ at fixed strain gives the isometric response, and the strain difference $\Delta \epsilon$ at fixed force gives the isobaric response. The free-end stroke measures how much the muscle shortens at zero load, while the blocking force measures the force it generates when held at its unloaded, unactuated length. The maximum strain marks the tensile strain at which the total and passive curves meet and the actuation-induced force increment vanishes. The specific work capacity combines force and stroke by quantifying the peak mechanical work per unit muscle mass. The test protocol is described in Methods. 

The force--strain curves and performance metrics in Figure~\ref{fig:quasistatic}C, D show improved contraction performance at higher nominal twist density within this tested range. The mean-curve specific work measure reached 19.7 \si{\joule\per\kilogram}, while the free-end contraction stroke reached \SI{16}{\percent}. Higher density produced a more pronounced gain in the contraction stroke than in the other three metrics. Some lower-twist-density samples also exhibited higher passive stiffness. The axial response of coiled actuators depends on their helical geometry, bending, and torsional properties~\cite{Wang2024TheActuators}. Differences in relaxed coil geometry, effective bending, and torsional response may therefore contribute to the observed variation. 

\begin{figure}[t!]
\centering
\includegraphics[width=\columnwidth,height=0.70\textheight,keepaspectratio]{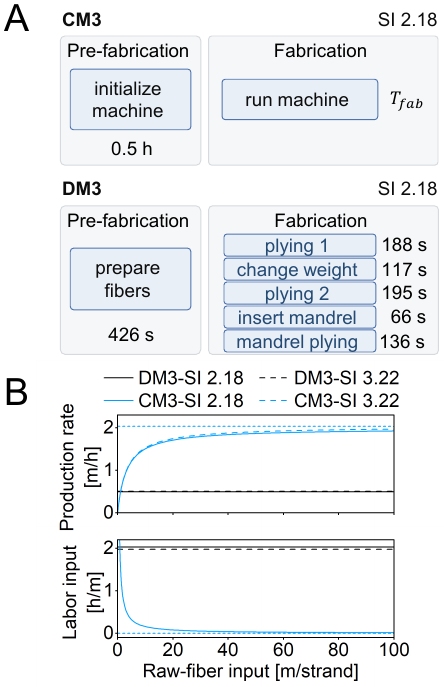}
\caption{Manufacturing workflows and estimated scalability. (A) Preparation and fabrication steps for CM3 and DM3 at SI 2.18, with process times. (B) Estimated average production rate (top) and human labor input per unit muscle length (bottom) versus raw-fiber input per strand. Black and blue curves denote DM3 and CM3, respectively. Solid and dashed curves correspond to SI 2.18 and 3.22, respectively. Short-dotted blue lines mark the limiting CM3 values. The estimates cover preparation and fabrication but exclude post-processing.}
\label{fig:scalability}
\end{figure}

Because twist density affected the quasi-static response in Figure~\ref{fig:quasistatic}, we matched the nominal twist densities of CM3 and DM3 muscles at each spring index to compare the two fabrication routes (Figure~\ref{fig:route-comparison}). The manufacturer-specified force and displacement resolutions of the DMA 850 (TA Instruments) are \SI{10}{\micro\newton} and \SI{0.1}{\nano\metre}, respectively. Figure~\ref{fig:route-comparison}A, B show the characterization results for CM3 and DM3 muscles fabricated at spring indices of 2.18 and 3.22. For both fabrication methods, the passive response of samples exhibits apparent nonlinear stiffening, while the total response is near-linear and softer than the passive response. As the spring index increases, samples from different routes tend to perform better in work capacity, max strain, and free-end stroke, but worse in blocking force. This indicates a spring-index-dependent trade-off between contraction stroke and actuating force. However, the fabrication route does not uniformly affect muscle performance and has a smaller impact than the spring index. Specifically, the relative performance trend between CM3 and DM3 shifts depending on the spring index, indicating that neither fabrication route consistently outperforms the other across all metrics.

\subsection{Manufacturing Scalability}

\begin{figure*}[t!]
\centering
\includegraphics[width=\textwidth,height=0.76\textheight,keepaspectratio]{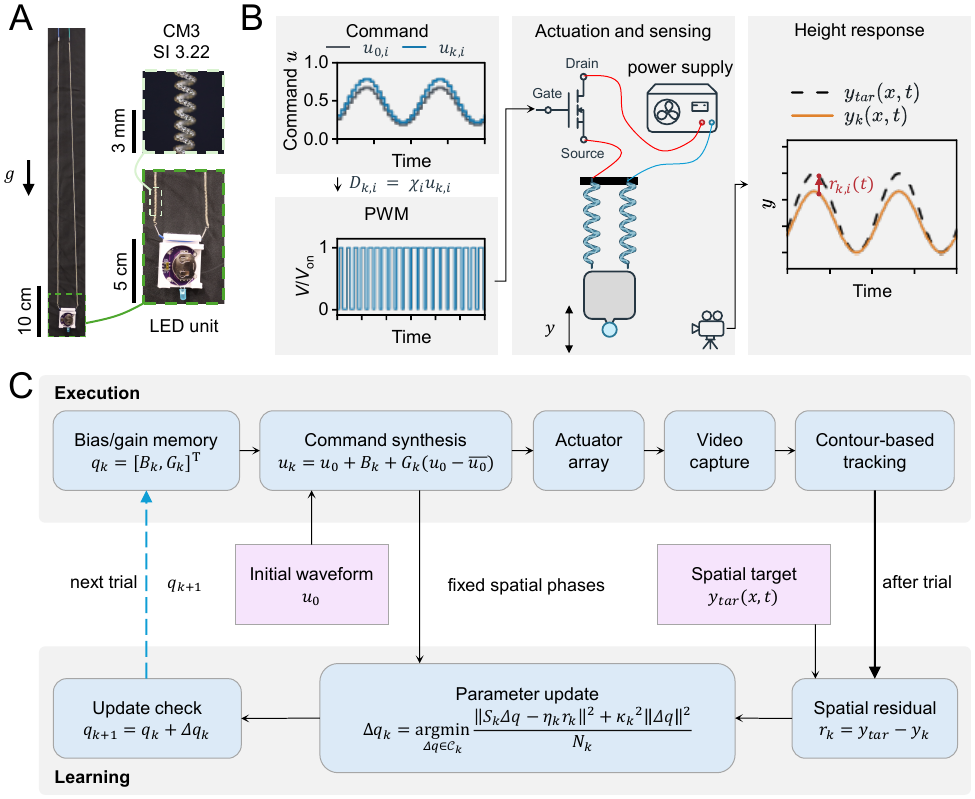}
\caption{Dynamic control of the TCPA-driven lighting unit via a trial-to-trial learning framework. (A) A lighting unit suspended by two long CM3 muscles at SI 3.22. Insets show the supercoil and LED unit. (B) Single-channel schematic showing the baseline and updated commands, the resistance-scaled PWM duty cycle, electrothermal actuation, and camera-based measurement of LED height. The red marker shows the residual between the time-aligned target and measured heights. (C) Execution-learning loop of the model-assisted control algorithm. Video-based contour tracking supplies the measured profile of luminous LEDs. After each trial, the spatial residual and model-based sensitivity inform a constrained bias and gain update. The updated command is checked before the next trial.}
\label{fig:array-control}
\end{figure*}

We assess the scalability of the CM3 to evaluate its industrial deployment. To compare the difference between CM3 and DM3, we compared their fabrication workflows in Figure~\ref{fig:scalability}A. For DM3, fiber preparation and sequential plying and coiling must be repeated for each finite-length batch (0.5~m of raw fiber). To control fabrication uncertainty and ensure consistency, we measured DM3 step times with a skilled, experienced operator. For CM3, we accounted for the setup time to evaluate the operator labor time. We do not need to account for the machine run itself as the process is fully automatic once started.

Using the corresponding process time, we estimated the batch-average production rate and labor input per unit muscle length for both spring indices (Figure~\ref{fig:scalability}B). As the input fiber length increases, the fixed initialization time becomes insignificant due to the large spool size used. For these longer runs, the human labor is decreased by 99.2 \%. In contrast, the corresponding DM3 quantities remain constant. As a result, the CM3 production rate approaches approximately four times that of DM3. These estimates cover the preparation and fabrication process, excluding annealing and post-processing due to the flexibility of annealing muscle length for CM3 collection spool. The \textit{SI Appendix} details the approximations and assumptions.

\subsection{Dynamic Control and Synchronization of TCPA Array}

To demonstrate how long TCPAs can work in concert, we built a 32-unit LED array. Commercial kinetic lighting systems use digital multiplex (DMX) compatible winches to raise and lower arrays of LED luminaires under real-time control, and such systems have been deployed in concert productions~\cite{KINETICLIGHTS2022KINETICTOUR}. We adopted this concept and applied our system by replacing motorized winches with long, CM3-fabricated TCPAs. 

Figure~\ref{fig:array-control}A shows the basic light unit, where two TCPAs, each 50~cm long, hang an LED unit. The LED unit is a standalone system with its own battery, while the electrically in-series TCPAs are powered by an external power system. To achieve large strokes, we used the higher-spring-index CM3 muscle because of its longer contraction stroke. The full array contains 32 units, arranged horizontally, labeled with subscript $i$ where $i=1...32$. The electrical circuit connects all units in parallel and controls them with multiple independent pulse-width modulation (PWM) signals. This section aims to control the TCPA array to form a kinetic, spatial sinusoidal wave. 

Because thermally driven TCPA dynamics strongly depend on the fabrication process \cite{Lamuta2018TheoryMuscles, Giovinco2020DynamicTCAMs, Hammond2022RobustMuscles}, it is considered to be challenging to precisely coordinate array motion. We used model-assisted iterative learning control to coordinate the multiple-input, multiple-output (MIMO) array~\cite{Gunnarsson2001OnOptimization, Pierallini2023ARobots}. To synchronize the array, each channel tracks a target trajectory with its assigned phase in the traveling sine wave. After each trial, the controller uses the measured spatial error to update each channel's bias and gain independently (Figure~\ref{fig:array-control}C). All channels use a common 0.5 s command interval. At trial $k$, we adjust the initial command waveform $u_{0, i}(t)$ with $B_{k, i}$ and $G_{k, i}$ to obtain the updated command $u_{k, i}(t)$ for channel $i$ (see the \textit{SI Appendix} for how we derive the initial command from the calibrated response model). We define the PWM duty cycle as $D_{k, i}(t)=\chi_i u_{k, i}(t)$, where $\chi_i$ is a fixed resistance-scaling factor (Figure~\ref{fig:array-control}B). We use the same initial waveform and spatial phases in all trials, with $u_k=u_0+B_k+G_k(u_0-\bar{u}_0)$. We record the motion and use LED contour-based tracking to obtain the array's spatial profile $y_k$. 

After each trial $k$, we compare the measured profile $y_k$ with the target profile $y_{\mathrm{tar}}$ to obtain the residual $\boldsymbol{r}_k$. The model estimates how changes in bias and gain would move the LEDs, and we use that estimate to choose a correction for the next trial. Because the estimate is most reliable for small changes, we avoid trying to correct the entire error in one update. In Figure~\ref{fig:array-control}C, the sensitivity $\boldsymbol{S}_k$ represents this estimate. The learning fraction $\eta_k$ sets how much of the residual is targeted by the update, and $\kappa_k$ sets the penalty on large changes in bias and gain. The feasible set $\mathcal{C}_k$ allows only updates that keep the PWM duty cycle within its bounds, limit how much the update changes it at any time point, and prevent its peaks and troughs from swapping. The objective is divided by $N_k$, the number of valid samples for that channel. After checking the resulting command, we apply the update $\boldsymbol{q}_{k+1}=\boldsymbol{q}_k+\Delta\boldsymbol{q}_k$ for the next trial. The Methods section contains the detailed tracking procedure and error measures. The \textit{SI Appendix} gives details of the channel-response model, calibration fitting and held-out evaluation, the initial waveform, and learning sensitivity. Figure~S1 shows the fitted response maps and a calibration example, and Figure~S2 shows the complete M8 calibration recording.

\begin{figure*}[t!]
\centering
\includegraphics[width=\textwidth,height=0.76\textheight,keepaspectratio]{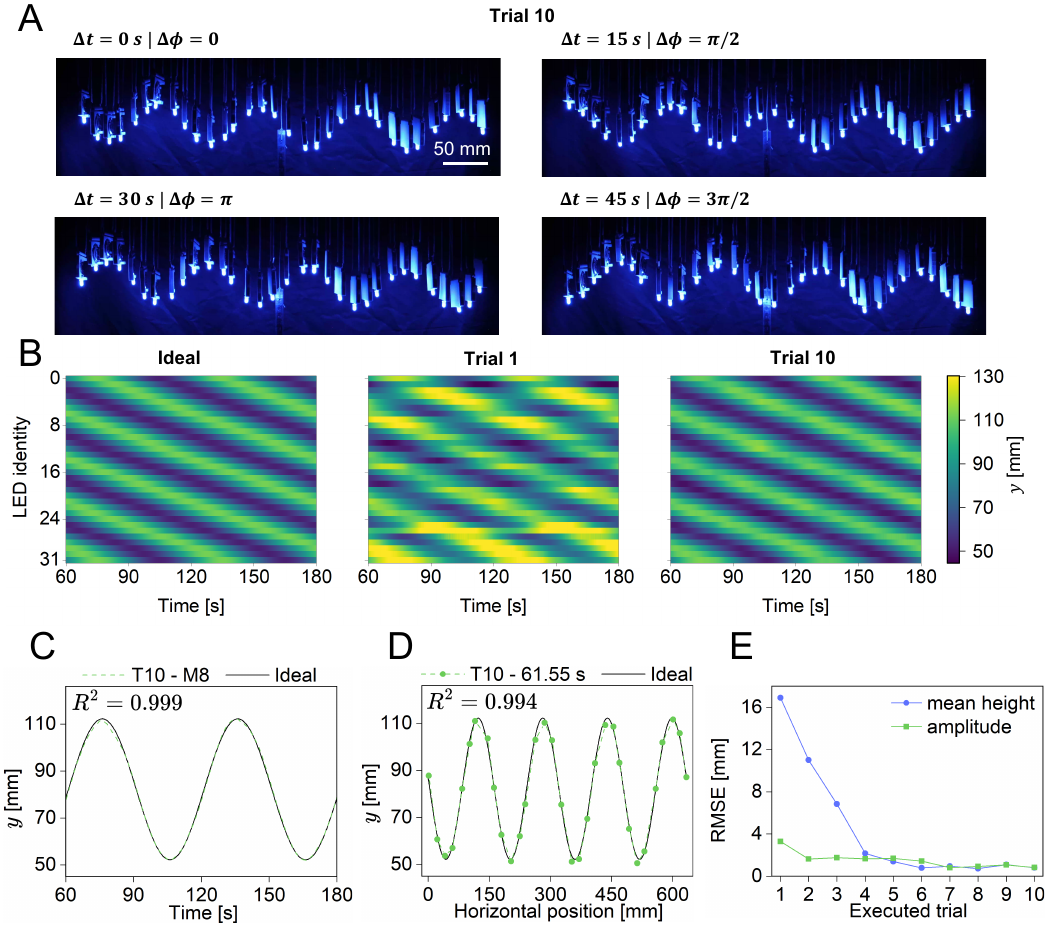}
\caption{Traveling-wave motion and improvement across learning trials. (A) Trial 10 (T10) photographs at times $\Delta t=0$, 15, 30, and 45~s, corresponding to temporal phase advances $\Delta\phi=0$, $\pi/2$, $\pi$, and $3\pi/2$. (B) Target and measured spatiotemporal vertical-position maps for trials 1 and 10 over 60--180~s. (C) Temporal trajectory of LED M8 in trial 10, selected for the lowest root-mean-square error (RMSE) relative to the target among channels with complete coverage. (D) Spatial profile at 61.55~s in trial 10, selected for the lowest target RMSE among complete 32-LED frames. Green curves and markers in (C) and (D) show measurements, and black curves show the target. (E) RMSE in mean height and amplitude over ten executed trials.}
\label{fig:wave-results}
\end{figure*}

To evaluate the performance of the trial-to-trial learning framework, we conducted a ten-trial learning experiment to generate a traveling sinusoidal wave using the TCPA array. The target wave is given by

\begin{align} 
y_{\mathrm{tar}}(x,t)=y_0+A\sin\left(\frac{2\pi t}{T}-\frac{2\pi(x-x_0)}{\lambda}\right),
\label{equation: TravelingWave}
\end{align}

where $x$ is the measured initial horizontal position of a given LED, $x_0$ is that of the first LED, and $t$ is the command time measured from the start of the trial. Each LED's spatial phase is set by its measured horizontal offset from the first LED. The amplitude $A$ is 30~mm, about 6\% of the muscle length. The period $T$ is 60~s, and the wavelength $\lambda$ is 158.4~mm. The mean height $y_0$ is 82.2~mm above the initial array-average position. The target spans four wavelengths across the array. 

Figure~\ref{fig:wave-results} shows the resulting wave motion and its improvement as the learning trials progress. In Figure~\ref{fig:wave-results}A, we demonstrate the traveling wave formed by the TCPA array with four snapshots taken at 15~s intervals over one period. To quantitatively evaluate the improvement from trial 1 to 10, we compared their spatiotemporal profiles with the ideal wave in Figure~\ref{fig:wave-results}B. The profile for trial 10 more closely resembles the ideal wave than that of trial 1, indicating greatly improved coordination of the actuator array after repeated trials. 

To further examine the resulting motion, we selected LED M8 as an illustrative example and compared its temporal response during trial 10 with the target sinusoid in Figure~\ref{fig:wave-results}C. The measured trajectory agreed closely with the target, with an $R^2$ of 0.999. The selected spatial profile at 61.55~s followed the target wave, with an $R^2$ of 0.994 (Figure~\ref{fig:wave-results}D). To assess the consistency of these results, we calculated $R^2$ values for the full temporal trajectories of all 32 LEDs and for 36 spatial profiles sampled throughout the analyzed interval in trial 10. The corresponding temporal and spatial distributions had median $R^2$ values of 0.991 and 0.988, respectively (\textit{SI Appendix}, Figure~S3a,b). Figure~\ref{fig:wave-results}E shows the changes in root-mean-square error (RMSE) for mean height and amplitude over the ten trials. For each trial, we calculated the RMSE separately for mean height and amplitude:

\begin{equation}
\mathrm{RMSE}(f)=\sqrt{\frac{1}{32}\sum_{i=1}^{32}(\widehat{f}_i-f_{\mathrm{tar},i})^2},
\label{eq:rmse}
\end{equation}

where $\widehat{f}_i$ and $f_{\mathrm{tar},i}$ are the fitted and target values for channel $i$. Both errors decreased overall, although the improvement was not strictly monotonic. By trial 10, the RMSE values for mean height and amplitude were 0.81 and 0.83~mm, respectively.

\section{Discussion and Conclusion}

This study introduces a continuous manufacturing method for supercoiled muscles to expand their application range, especially for applications requiring large contractile actuators. We built a twist-density model to guide the selection of the manufacturing parameters based on the designed muscle performance. For demonstration, we implemented an adaptive control algorithm on an LED array to show coordinated actuation. These results provided a way to produce long TCPAs and integrate them into systems that require many actuators.

CM3 enables continuous fabrication of supercoiled TCPAs with a Nichrome heating wire embedded at the center of the nylon ply. As demonstrated in our previous work~\cite{Tsai2026HierarchicalRobotics}, the specific architecture of supercoiled muscles combines electrothermal actuation with improved thermal uniformity. In this study, we synchronized the TCPA array using open-loop MIMO trial-to-trial learning with independent channel updates.

To guide the manufacturing and predict muscle performance, we developed a geometric-kinematic model to calculate the nominal twist density of fabricated muscles from motor rotational speeds. In our experiments, we found that increasing muscle twist density always increased specific work and maximum contraction stroke within our test range. By combining these principles, we built the model to guide the basic selection of CM3 manufacturing parameters for a desired muscle response. However, the current model predicts twist density only for an ideal case and neglects nylon-fiber deformation, which may contribute to the error we saw in Figure~\ref{fig:model}E. In addition, the characterization method works only under quasi-static conditions and thus cannot capture dynamic effects. 

We compared the scalability of CM3 to DM3 by evaluating production rate and labor inputs. As raw-fiber input increases, the estimated CM3 production rate approaches about four times that of DM3, and operator labor per meter approaches zero. However, we exclude the post-processing steps, including annealing and mandrel removal. This is because those two methods perform inconsistently during post-processing. DM3 annealing capacity depends heavily on the number of parallel frames we put in the annealing setup, while CM3 might even skip a second annealing. The main problem with our manufacturing method is mandrel removal, as the muscle and mandrel remain intertwined after collection. For future development, we will study a dedicated extraction machine or a water-soluble sacrificial mandrel to further improve automation.

The long CM3 muscles were succesfully used to demonstrate coordinated motion in a 32-unit LED array, with each unit suspended by two muscles approximately 0.5~m long. After each trial, the learning algorithm updates the control parameters using motion measured in the preceding trial. RMS error converged consistently across repeated learning experiments, including tests with different muscle lengths and muscle replacements. These observations suggest that the learning strategy can accommodate the actuator variations encountered in our experiments. Its limits remain to be established through controlled changes in load and environmental conditions. Previous cyclic life studies from our group showed that actuator length drifts even with stable contraction stroke, but eventually reaches a steady state value~\cite{Tsai2025HighActuators}. The commercial use of TCPA would require their pre-cycling in the factory. Nonetheless, this study provides practical guidelines to enable consistent long-duration synchronous operation. 

In summary, we developed CM3 to continuously fabricate supercoiled artificial muscles and proposed a guide for selecting manufacturing parameters by using a geometric-kinematic model and mechanical characterization. The lighting array experiments demonstrate effective adaptive control of long muscle arrays to coordinate their motions. Further development of mandrel removal and validation over longer production runs could extend CM3 to larger assemblies requiring many long, individually controlled muscles. With the continuous fabrication of supercoiled TCPAs and the adaptive control demonstrated with the 32-unit array, we envision using continuously manufactured TCPAs in larger robotic systems and other industrial applications that require massive actuation.

\section{Methods}

\subsection{Fabrication and thermal processing}
We plied three nylon fibers around a Nichrome heating wire and then coiled them around a mandrel (as in Figure~\ref{fig:manufacturing}). We varied the mandrel diameter to obtain two spring indices: 2.18 and 3.22. We fabricated the DM3 muscles using the same twist density as their CM3 counterparts. The annealing procedure involved placing the samples into a \SI{170}{\celsius} peanut oil bath. DM3 was annealed for 4 hours in the first stage and 10 hours in the second. CM3 was annealed for 10 hours in the first stage and 4 hours in the second. The muscles were clamped to aluminum frames with screws and then allowed to cool. The mandrel stayed in place until final removal.

\subsection{Quasi-static characterization}
For each type, we tested 5 samples on a TA Instruments Discovery DMA 850 dynamic mechanical analyzer with both ends in grips and a loading and unloading rate of \SI{10}{\milli\metre\per\minute}. For the passive force--displacement curve, we determined the resting length at zero force using the load cell, loaded the sample in tension, and unloaded it back to zero force. We then heated the sample at zero force by passing current through its heating wire. We adjusted the current to maintain a target surface temperature of \SI{120}{\celsius} for all quasi-static tests, monitored with a FLIR A700 thermal camera. We recorded the stabilized strain at zero force as the free-end stroke, then loaded the heated sample in tension again at the same temperature to obtain the total force--displacement curve. We analyzed the passive-total responses according to the procedure of Wang et al.~\cite{Wang2026CharacterizationRegime}. For the twist-density series, we took the four metrics shown in Figure~\ref{fig:quasistatic}B from the average total and passive curves. Specific work was the maximum of $-\epsilon\overline{F}_{\mathrm{total}}(\epsilon)L_{\mathrm{g}}/m$, with $L_{\mathrm{g}}=20$~mm and $m=0.010$~g. For Figure~\ref{fig:route-comparison}, we divided the peak work from one total force--displacement trace per group by the corresponding mass (at SI~2.18 and 3.22: 10.70 and 12.09~mg for CM3, 14.13 and 11.52~mg for DM3).

\subsection{Twist-density measurements}
We marked a 0.100~m length of precursor fiber and recorded the time taken to consume the entire marked length. Then, we calculated the experimental twist density by normalizing the total twist from motor 1 rotation by the length consumed. For each spring index, we ran the test three times. The error bars in Figure~\ref{fig:model}E show the standard error of the mean, and the reported prediction differences use the experimental mean as the denominator.

\subsection{Array tracking and analysis}
We recorded each trial on video, tracked the contours of all 32 LEDs, converted their pixel positions to mm, and compared them with the target wave. With those data, we evaluated each LED's temporal motion and the spatial positions of all LEDs at different times. For Figure~\ref{fig:wave-results}E, we fitted each trajectory with a sinusoid of period 60~s over a common two-period window and computed separate RMSEs for mean height and amplitude across the 32 LEDs (\textit{SI Appendix}, Trial-to-trial array learning). The \textit{SI Appendix} (Figure~S3) provides temporal and spatial $R^2$ distributions and their calculation.

\section*{Acknowledgments}
This work was supported by the U.S. Office of Naval Research (grant N00014-22-1-2569) and the Grainger College of Engineering Strategic Research Initiative. We used artificial intelligence (AI) tools to assist with parts of the mathematical modeling and code development.

\section*{Author contributions}
L.C. and S.H.T. designed research; L.C., S.X., and J.Y. performed research; L.C. and S.H.T. analyzed data; L.C. and Q.W. established the characterization method and mathematical model; L.C. and S.H.T. wrote the article.

\section*{Conflict of Interest}
We declare no competing interests.

\section*{Data Availability Statement}
All data are included in the article and/or \textit{SI Appendix}.

\bibliographystyle{unsrtnat}
\bibliography{references}
\end{document}


\maketitle

This Supplementary Information document provides further details of the experimental characterization, manufacturing analysis of the CM3 actuators, control model, calibration methods, and additional experimental results pertaining to the controller learning performance.

\section{Supplementary methods}

\subsection{Twist-density model}

Table~\ref{tab:si-geometric-symbols} lists the symbols used in the geometric and kinematic model. For the continuous muscle manufacturing method (CM3), we used 0.20 mm nylon fibers and 0.0762 mm Nichrome heating wire for both spring indices (SI). For SI = 2.18 and 3.22, we used two different nylon mandrel sizes: 0.53 and 1 mm. The motor settings (1/2/4) used 120/33/0.5 rpm and 155/30/0.5 rpm for the two SIs. We modeled the collection considering the winding-layer centerline, with $D_{\mathrm{s}}=20\,\mathrm{mm}+2(R_{\mathrm{c}}+a+b)$. The details of the model have already been discussed in the main text, so we don't repeat them here.

We calculated the experimental twist density as follows:

\begin{equation}
\rho_{\mathrm{exp}}=\omega_1 \Delta t / L_0,
\end{equation}

where $L_0=0.100$ m, $\Delta t$ in seconds, and $\omega_1$ in rad/s.

\subsection{Manufacturing rate and labor estimates}
\label{sec:si-manufacturing-rate}

In Figure~6B, the raw-fiber input per strand, $L_{\mathrm{in}}$, ranges from 0.5 to 100~m in 0.5~m increments ($n=1$ to 200). For either fabrication method, we approximate the axial length of the resulting muscle by

\begin{equation}
L_{\mathrm{out}}=L_{\mathrm{in}}\sin18^\circ=n\ell,
\qquad \ell=154.5~\mathrm{mm}.
\end{equation}

The DM3 procedure follows Tsai et al.~\cite{Tsai2026HierarchicalRobotics}. Three nylon fibers are cut from the spool to 0.5~m in length and attached to the DM3 setup described in our previous work. From Figure~6A, this procedure takes 425.9 s for fiber preparation and setup, 187.71 s for the first plying, 116.73 s for the weight change, 195 s for the second plying, and 66.2 s for the mandrel setup. The remaining step, mandrel plying, takes 136.06 s for SI 2.18 and 107.2 s for SI 3.22.

For CM3, we used 1800 s for initialization, $t_0$, once per run. We estimate its average speed from collection onto the first spool layer. In one turn, a muscle of diameter $D_{\mathrm{muscle}}$ on the 20 mm spool ($D_0$) covers

\begin{equation}
s_1=\sqrt{D_{\mathrm{muscle}}^2+\left[\pi(D_0+D_{\mathrm{muscle}})\right]^2}.
\end{equation}

For collection at 0.5 rpm, a turn lasts 120 s and $v_1=s_1/120$. The SI 2.18 muscle is 1.10 mm in diameter, giving 279.67 s per segment. With SI 3.22 we have a diameter of 1.57 mm and a segment time of 273.54 s.

Here $t_D$ is the time for a complete DM3 cycle and $t_C$ is the CM3 time per segment. Including the setup time, the output in m/h is

\begin{equation}
\dot L_{\mathrm{out,D}}=\frac{3600n\ell}{nt_D},
\qquad
\dot L_{\mathrm{out,C}}=\frac{3600n\ell}{t_0+nt_C}.
\end{equation}

DM3 stays at 0.4933 m/h for SI 2.18 and 0.5062 m/h for SI 3.22. CM3 starts with the cost of setup and gains in rate as more raw fiber is used, approaching 1.9889 and 2.0335 m/h. These limits are roughly four times the DM3 rates.

The labor estimate includes all time an operator spends making each DM3 segment, including the full preparation and fabrication process. For CM3, that time is 0.5 h for setup, with no further operator work during the run. We divide by the finished muscle length to express labor in h/m:

\begin{equation}
\mathcal L_{\mathrm{D}}=\frac{t_D}{3600\ell},
\qquad
\mathcal L_{\mathrm{C}}=\frac{0.5}{L_{\mathrm{in}}\sin18^\circ}.
\end{equation}

The two DM3 values are 2.0272 and 1.9753 h/m. For CM3, the same half hour is divided by more muscle as the run gets longer, so $\mathcal L_{\mathrm{C}}$ tends to zero.

\subsection{Geometric collection spool capacity}
\label{sec:si-spool-capacity}

For the SI 2.18 muscle, we estimate the maximum collection spool capacity from the spool and muscle dimensions: $D_0=20$~mm, winding width $W=80$~mm, maximum wound diameter $D_{\max}=72$~mm, and muscle diameter $D_{\mathrm{muscle}}=1.10$~mm. With the assumption of a tight winding and square-packed layers, we get the equation:

\begin{equation}
n_w=\left\lfloor\frac{W}{D_{\mathrm{muscle}}}-1\right\rfloor=71,
\qquad
N_{\mathrm{layer}}=\left\lfloor\frac{D_{\max}-D_0}{2D_{\mathrm{muscle}}}\right\rfloor=23,
\end{equation}

where $n_w$ is turns per layer and $N_{\mathrm{layer}}$ is the number of layers. For layer $i$, the muscle centerline diameter is $D_0+(2i-1)D_{\mathrm{muscle}}$. With winding pitch $D_{\mathrm{muscle}}$, the capacity is

\begin{equation}
L_{\mathrm{cap}}=
\frac{n_w}{1000}
\sum_{i=1}^{N_{\mathrm{layer}}}
\sqrt{D_{\mathrm{muscle}}^2+\left[\pi\left(D_0+(2i-1)D_{\mathrm{muscle}}\right)\right]^2}
=232.4068~\mathrm{m}\approx232~\mathrm{m}.
\end{equation}

This is an ideal geometric storage capacity, and its value is largely limited by the maximum wound diameter. The same calculation gives approximately 111.1~m for SI = 3.22.

\subsection{Channel-response model and calibration}
\label{sec:channel-response}

We fitted a separate empirical response model for each lighting channel. The lighting unit consists of an LED suspended by two muscles electrically connected in series. Each channel receives a drive command $u_i(t)$ and responds by raising the LED height. We built a model to relate the drive command to LED height change. In the model, the predicted height combines the fast stroke displacement $y_{\mathrm{f}}$ and the slow drift displacement $y_{\mathrm{s}}$:

\begin{equation}
\widehat y(t)=y_{\mathrm{rest}}+y_{\mathrm{f}}(t)+y_{\mathrm{s}}(t),\qquad
\dot y_{\mathrm{f}}=\frac{Q(u_{\mathrm{d}})-y_{\mathrm{f}}}{\tau},\qquad
\dot y_{\mathrm{s}}=\frac{c_s u_{\mathrm{d}}-y_{\mathrm{s}}}{\tau_s},\qquad
u_{\mathrm{d}}(t)=u(t-t_{\mathrm{d}}).
\label{eq:channel-response}
\end{equation}

Here $y_{\mathrm{rest}}$ is the measured stationary reference height. Driven by the current, the fast component approaches the displacement $Q(u_{\mathrm{d}})$. Its time constant $\tau$ has two parts: $\tau_\uparrow$ when $Q(u_{\mathrm{d}})\ge y_{\mathrm{f}}$ and $\tau_\downarrow$ when $Q(u_{\mathrm{d}})< y_{\mathrm{f}}$, describing the rise and recovery rates separately. The slow component has its own time constant $\tau_s$. It represents gradual displacement drift and residual effects from earlier actuation.

At each calibration level, we applied three identical drive pulses with cooling between pulses. We used the first two pulses and their cooling intervals for fitting. We held out the third pulse and its cooling interval to assess how well the fitted model predicts a repeat response at the same drive level. The fast and slow displacements started at zero at the beginning of the recording and evolved continuously without resetting between pulses.

We modeled the fast equilibrium displacement $Q(u_{\mathrm{d}})$ by linear interpolation between six knots, at $u_{\mathrm{d}}=0, 0.2, \ldots, 1$, with $Q(0)=0$. The knot spacing of 0.2 is distinct from the 0.1 increments in the calibration pulse levels (Figure~\ref{fig:si-full-calibration}). The fitted parameters $\theta$ specify the shape of $Q$, the three time constants $\tau_\uparrow,\tau_\downarrow,\tau_s$, the slow-response coefficient $c_s$, and the delay $t_{\mathrm{d}}$. The measured reference height $y_{\mathrm{rest}}$ remained fixed.

At each training time $t_j$, we compared the predicted height $\widehat y(t_j;\theta)$ with the measured height $y_{\mathrm{exp}}(t_j)$. We adjusted the parameters $\theta$ to minimize the weighted error using SciPy's \texttt{soft\_l1} loss, a smooth approximation to the absolute-value loss\footnote{\href{https://docs.scipy.org/doc/scipy/reference/generated/scipy.optimize.least_squares.html}{SciPy \texttt{least\_squares} documentation: loss functions.}}:

\begin{equation}
\min_\theta\sum_{j\in\mathcal T}
\operatorname{softL1}\!\left(\sqrt{w_j}\,[\widehat y(t_j;\theta)-y_{\mathrm{exp}}(t_j)]\right),
\label{eq:response-fit}
\end{equation}

where $\mathcal T$ is the training dataset. The weights $w_j$ balance heating, early cooling, and later cooling to prevent longer intervals from dominating the fit. The soft-$L_1$ loss $\operatorname{softL1}$ reduces the influence of large prediction errors. We ran bounded nonlinear least-squares fits in SciPy~\cite{Virtanen2020SciPyPython} using three sets of initial guesses for the time constants and got the fit with the lowest training objective.

With the fitted parameters held fixed, we compared the predicted and measured trajectories during the third pulse and its cooling interval. Figure~\ref{fig:si-response-model} shows the fitted maps for all 32 channels and three M8 pulses at $u=0.4$. Figure~\ref{fig:si-full-calibration} shows the complete M8 calibration recording.

For a desired target \(y_{\mathrm{tar}}(t)\), we only use the fast-response model to derive the initial drive command:

\begin{equation}
u_0(t)=Q^{-1}\!\left[
y_{\mathrm{tar}}(t+t_{\mathrm{d}})-y_{\mathrm{rest}}
+\tau\,\dot y_{\mathrm{tar}}(t+t_{\mathrm{d}})
\right].
\label{eq:initial-command}
\end{equation}

\subsection{Trial-to-trial array learning}

As introduced in the main text, we developed a model-assisted trial-to-trial learning algorithm ~\cite{Gunnarsson2001OnOptimization, Pierallini2023ARobots} to control TCPA array behavior. For each channel, it starts with the initial drive command from Equation~\eqref{eq:initial-command} and updates its bias $B$ and gain $G$ after each trial. The base waveform and spatial phases remain fixed across trials. During the full-amplitude traveling-wave stage, the actuation command is defined as:

\begin{equation}
u_{k,i}(t)=u_{0,i}(t)+B_{k,i}+G_{k,i}\left[u_{0,i}(t)-\overline{u}_{0,i}\right],
\label{eq:array-command}
\end{equation}

where $i$ represents the channel number, $k$ is the trial number, and $\overline{u}_{0,i}$ is the mean base command over this stage. The updated bias $B_{k, i}$ shifts the waveform mean, and the gain $G_{k, i}$ adjusts the waveform amplitude. We write these two parameters as $q_{k, i}=[B_{k, i},G_{k, i}]^{\mathsf{T}}$ and then convert the updated command into pulse-width modulation (PWM) signals to control the muscle array. The corresponding PWM duty cycle is given as:

\begin{equation}
D_{k,i}(t)=\chi_i u_{k,i}(t),\qquad
\chi_i=\frac{R_i^{\mathrm{elec}}}{2000\,\Omega},
\label{eq:pwm-duty}
\end{equation}

where $R_i^{\mathrm{elec}}$ is the electrical resistance measured on channel $i$. The PWM signals regulate electrical power to each muscle channel. 

After each trial, we used LED contour tracking to obtain the measured array height $y_k$. We set the target's spatial phases from the measured initial horizontal positions and kept those phases fixed across trials. In each trial, we used one common time shift to align the target with the measured array motion before calculating the residual. We then calculated the residual as $\boldsymbol{r}_k=y_{\mathrm{tar}}-y_k$.  

We use the fast response of the calibrated model to estimate how small changes in bias and gain affect the mean height and amplitude. For channel $i$ in trial $k$, we simulate three commands: the command $u_{k,i}(t)$ used in that trial, the same command with only the bias perturbed, and the same command with only the gain perturbed. We fit a sinusoid to each predicted height trajectory to obtain its mean $\mu$ and amplitude $A$. Comparing each perturbed prediction with the unperturbed prediction gives one column of the local Jacobian:

\begin{equation}
J_{k,i}=
\begin{bmatrix}
\partial\mu/\partial B & \partial\mu/\partial G\\
\partial A/\partial B & \partial A/\partial G
\end{bmatrix}.
\label{eq:feature-sensitivity}
\end{equation}

The finite-difference step size we used is 0.0005. If either column cannot be estimated without exceeding the command bounds, we skip the update for that channel. The calibrated model parameters are fixed across trials, but we recompute $J_{k, i}$ around the command used in each trial.

The Jacobian describes changes in mean height and amplitude. To turn those changes into a height prediction at each valid sample time, we use the shape of the sinusoid fitted to the measured motion:

\begin{equation}
\boldsymbol{S}_{k,i}(t)=J_{k,i}^{(\mu)}+\psi_{k,i}(t)J_{k,i}^{(A)},\qquad
\Delta y_i(t)\simeq \boldsymbol{S}_{k,i}(t)\Delta q_{k,i}.
\label{eq:height-sensitivity}
\end{equation}

Here, $\psi_{k,i}(t)$ is the sinusoid fitted to the measured height of channel $i$ in trial $k$, normalized to zero mean and unit amplitude. The result $\boldsymbol{S}_{k, i}$ is fixed during the parameter update. The measured residual $\boldsymbol{r}_k$ tells the optimizer how much correction is needed, while $\boldsymbol{S}_{k, i}$ predicts the change in height $\Delta y_i(t)$ given the candidate bias and gain. The accepted update sets the bias and gain for the next trial, whose command is then used to recompute the sensitivity for the next trial.

Before each update, we evaluated the mean height and amplitude separately for each channel using native-data coverage, baseline checks, cycle repeatability, and stability across observation windows. When both measurements passed these checks, we updated bias and gain together. If only the mean height passed, we updated only the bias; if only the amplitude passed, we updated only the gain. The other parameter retained its previous value. If neither passed, we either held both parameters or applied a conservative bias-only update.

For each channel with both measurements qualified, we stacked the sample-wise sensitivities at the $N_k$ valid times into $\boldsymbol{S}_k$ and solved the constrained update in main-text Figure~7C for $\Delta\boldsymbol{q}_k$. The figure omits the channel index $i$; the residual $\boldsymbol{r}_k$ uses the same valid samples. The sensitivity describes the response near the current command, so large parameter changes can make its predictions less reliable. We therefore target only 75\% of the measured residual ($\eta_k=0.75$) and penalize the squared size of the parameter change with coefficient $\kappa_k^2$, where $\kappa_k=0.02\sigma_{\max}(\boldsymbol{S}_k)$. Here $\sigma_{\max}(\boldsymbol{S}_k)$ is the largest predicted waveform change, in Euclidean norm, for a unit change in the bias--gain vector. The 2\% sets the scale of the penalty; it does not cap the update. If the predicted height change per unit parameter change is below this reference, the penalty exceeds the squared predicted height change and discourages large adjustments with little effect. The sum of the squared residual and penalty terms is divided by $N_k$. We then use the accepted bias and gain to generate the next command.

To calculate the trial-level metrics in main-text Figure~8E, we fitted a 60~s sinusoid to each LED trajectory over the same two-period window. For each trial, we used the RMSE defined in the main text to compare the fitted and target mean heights and amplitudes separately across all 32 LEDs. These RMSE values summarize tracking performance and are not used to compute the update.

\clearpage
\section{Supplementary tables and figures}
\renewcommand{\thefigure}{S\arabic{figure}}

\begin{table}[htbp]
\centering
\caption{Symbols used in the geometric and kinematic model of the continuous muscle manufacturing method (CM3).}
\label{tab:si-geometric-symbols}
\begin{tabular}{l>{\raggedright\arraybackslash}p{0.68\textwidth}c}
Symbol & Definition & Unit \\
\midrule
$a,\,a_{\mathrm{w}}$ & Nylon fiber radius, Nichrome wire radius & mm \\
$R_{\mathrm{m}}$ & Mandrel radius & mm \\
$b$ & Ply radius & mm \\
$R_{\mathrm{p}}$ & Outer ply radius, $R_{\mathrm{p}}=a+b$ & mm \\
$R_{\mathrm{c}}$ & Radius of the coiled ply centerline & mm \\
$\beta,\,\alpha_{\mathrm{c}}$ & Nylon fiber helix angle, Coiled structure helix angle & $^\circ$ \\
$p_{\mathrm{p}},\,p_{\mathrm{c}}$ & Plied pitch, Coiled pitch & mm \\
$l_{\mathrm{p}},\,l_{\mathrm{c}}$ & One-turn plied nylon length, One-turn coiled length & mm \\
$\mathrm{SI}$ & Spring index defined as $\mathrm{SI}=R_{\mathrm{c}}/R_{\mathrm{p}}$ & -- \\
$\omega_1$ & CM3 motor 1 angular speed & rad/s \\
$\omega_2$ & CM3 motor 2 angular speed & rad/s \\
$\omega_4$ & CM3 motor 4 angular speed & rad/s \\
$D_{\mathrm{s}}$ & Effective collector diameter & mm \\
$v_0$ & Raw-fiber consumption speed & mm/s \\
$v_{\mathrm{m}}$ & Fabricated muscle collection speed & mm/s \\
$\rho$ & Twist density & krad/m \\
\bottomrule
\end{tabular}
\end{table}
\clearpage

\begin{figure}
\centering
\includegraphics[width=\textwidth]{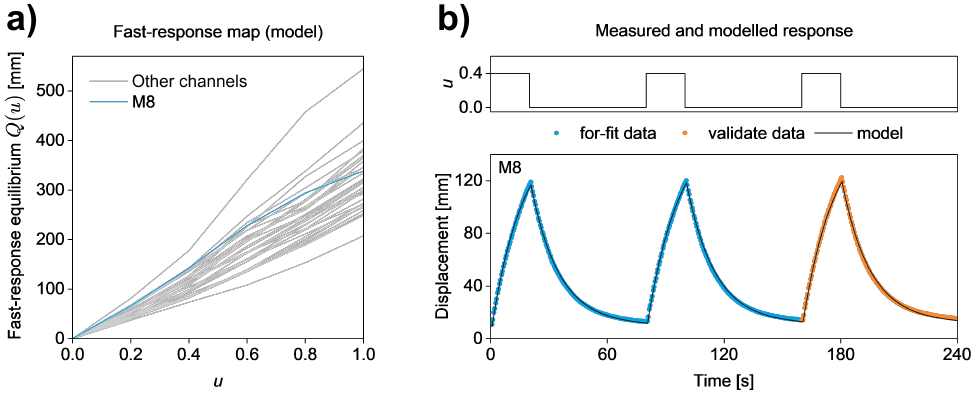}
\caption{Empirical channel-response model. (a) Fitted fast-equilibrium displacement maps $Q_i(u)$ for all 32 channels, with M8 highlighted. (b) Command (top) and displacement (bottom) for M8 during three $u=0.4$ pulses. Blue denotes the first two measured responses used for fitting, and orange denotes the third held out for validation. The model curve spans all three pulses.}
\label{fig:si-response-model}
\end{figure}
\clearpage

\begin{figure}
\centering
\includegraphics[width=\textwidth]{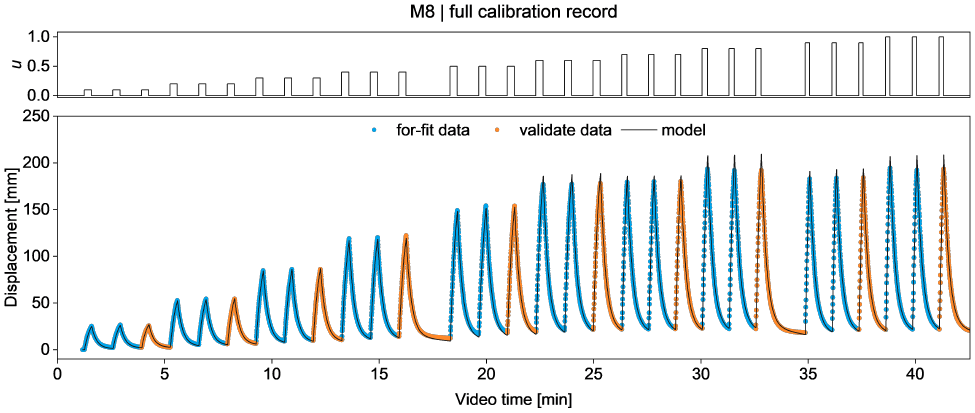}
\caption{Complete M8 calibration recording. The upper trace shows the drive command $u$, with three pulses at each level from 0.1 to 1.0. Blue points show the fitting intervals, orange points show the withheld third repeats, and the black curve shows the model results. The horizontal axis is video time.}
\label{fig:si-full-calibration}
\end{figure}
\clearpage

\begin{figure}
\centering
\includegraphics[width=\textwidth]{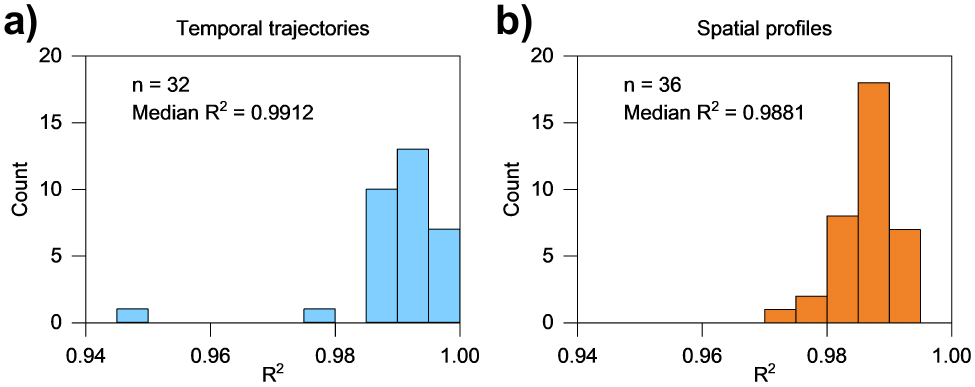}
\caption{Temporal and spatial tracking agreement in trial 10. (a) Temporal $R^2$ for the 32 LED trajectories, with a median of 0.9912. (b) Spatial $R^2$ for 36 native frames at the midpoints of 36 equal-duration intervals, with a median of 0.9881. We calculated $R^2=1-\frac{\sum_j(y_{\mathrm{exp},j}-y_{\mathrm{tar},j})^2}{\sum_j(y_{\mathrm{exp},j}-\overline{y}_{\mathrm{exp}})^2}$, summing over time for each LED in (a) and over LEDs for each frame in (b).}
\label{fig:si-tracking-r2}
\end{figure}
\clearpage

\begin{figure}
\centering
\includegraphics[width=\textwidth]{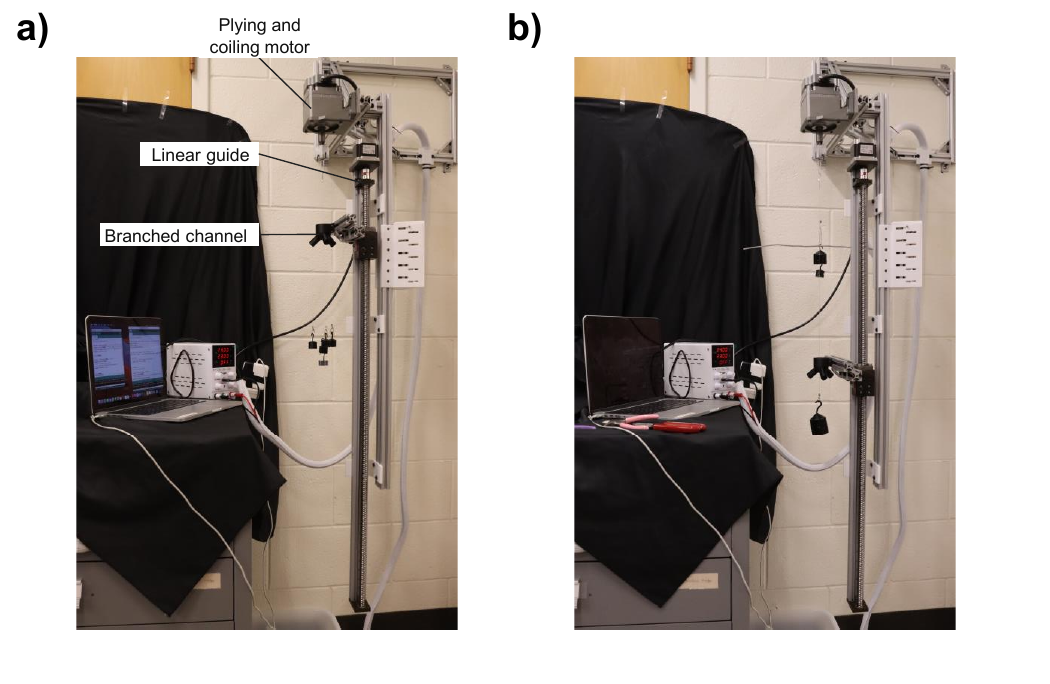}
\caption{Discrete muscle manufacturing machine (DM3). (a) The plying and coiling motor, linear guide, and branched channel are labeled. This is the plying step. (b) The same apparatus for the coiling step.}
\label{fig:si-dm3-apparatus}
\end{figure}
\clearpage

\begin{figure}
\centering
\includegraphics[width=\textwidth]{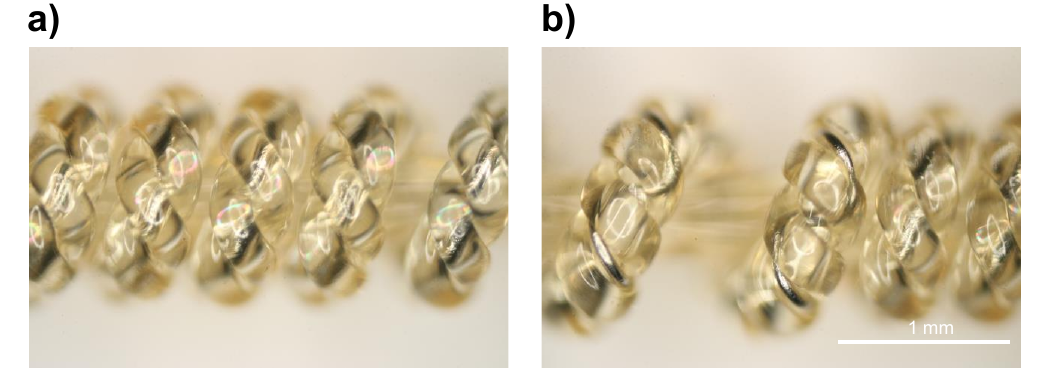}
\caption{Optical micrographs of supercoiled muscles fabricated at a spring index of 2.18, with motors 1, 2, and 4 set to 140, 33, and 0.5~rpm, respectively. (a) Uneven spacing between successive turns. (b) Distorted fiber plying structure. The scale bar is 1~mm and applies to both panels.}
\label{fig:si-ply-instability}
\end{figure}
\clearpage

\begin{figure}
\centering
\includegraphics[width=\textwidth]{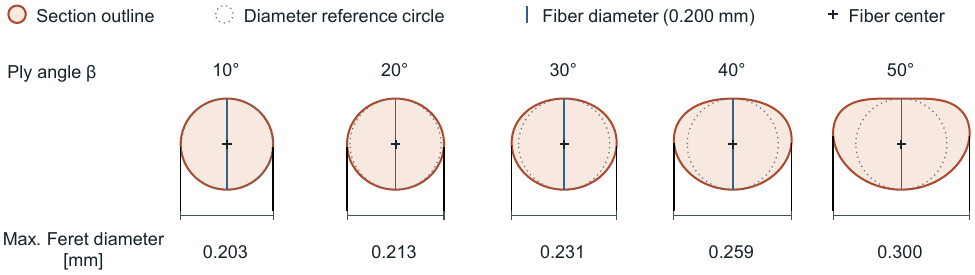}
\caption{Calculated cross-sections of a single CM3 nylon fiber normal to the ply axis (spring index 2.18). The ply angle $\beta$ varies from $10^\circ$ to $50^\circ$.}
\label{fig:si-fiber-section-atlas}
\end{figure}
\clearpage

\section*{Supporting Movies}

\noindent\textbf{Movie S1.} Continuous manufacturing of supercoiled artificial muscles. The CM3 machine plies nylon fishing lines with an electric heating wire, coils the plied assembly around a mandrel, and collects the resulting supercoiled twisted and coiled polymer actuator (SC-TCPA). Freeze frames identify the electric wire, nylon spool, and plied assembly. Playback speeds are indicated on screen.

\noindent\textbf{Movie S2.} Calibration of the LED array. The video shows representative heating and recovery at 20 \%, 60 \%, and 100 \% pulse-width modulation (PWM) duty cycles at 2 $\times$ speed. The final segment, shown at 6× speed, shows the LEDs rising toward a common height during the learning stage.

\noindent\textbf{Movie S3.} Traveling wave in the 32-channel LED array. One complete 60 s traveling-wave cycle is shown for each of Trials 1, 5, and 10 to illustrate how the wave changes over successive learning trials. All segments are played at 3 $\times$ speed.

\bibliographystyle{unsrtnat}
\bibliography{SI_references}